\documentclass[9pt,twocolumn]{article}
\usepackage[margin=1.5cm]{geometry}
\usepackage{amsmath,amssymb}

\usepackage[
    style=numeric-comp,
    sorting=none,
    giveninits=true,
    maxbibnames=3,       
    minbibnames=3        
]{biblatex}
\AtEveryBibitem{
    \clearfield{doi}
    \clearfield{issn}
    \clearfield{isbn}
    \clearfield{url}
    \clearfield{eprint}
    \clearfield{title} 
}

\usepackage{microtype}
\usepackage{bm}
\usepackage{mathptmx} 
\usepackage{xcolor}
\usepackage{float}
\usepackage[pdftex]{graphicx} 
\usepackage[english]{babel} 

\usepackage{enumitem} 
\usepackage{comment}

\usepackage{upgreek}

\usepackage[all]{nowidow} 
\usepackage{mathtools}
\usepackage{caption}
\usepackage{subcaption}

\begin{document} %

\title{Design and analysis of frozen regimes in multimode waveguides based on high order stationary points}

\author{
    {Kessem~Zamir- Abramovich$^{1}$, Filippo~Capolino$^{2}$, Jacob~Scheuer$^{1}$}\\
    {\footnotesize{$^{1}$School of Electrical Engineering Tel-Aviv University, Tel-Aviv, Israel}}\\
    {\footnotesize{$^2$ Department of Electrical Engineering and Computer Science, University of California, Irvine, California}}\\
    \date{} 
    }

\maketitle

\textbf{
    High-order stationary points (SPs), such as the degenerate band edge (DBE) and stationary inflection point (SIP), are exceptional point degeneracies that facilitate dramatic field enhancements, ultra-low lasing thresholds, and enhanced light-matter interactions. However, conventional multi-waveguide realizations typically suffer from stringent multi-layer alignment tolerances and fabrication complexity. Here, we present a systematic methodology for engineering SPs of order three and four in multimode silicon waveguides using a standard, single-etched Silicon-on-Insulator (SOI) process. We present realistic 3D designs employing non-symmetric gratings. Specifically, we show that an SIP can be induced by introducing gratings with two sub-periodicities within the multimode waveguide.
    We also analyze numerically a finite multimode waveguide exhibiting a DBE, revealing $Q$-factor scaling proportional to $\sim N^5$, thus confirming the signature of high-order SP properties in realistic designs. Our work offers a robust, fabrication-friendly pathway toward scalable, integrated extreme slow-light photonic devices.  
}

The frozen-mode regime refers to a class of high-order exceptional point (EP) degeneracies, a.k.a. stationary points (SPs), in the modal dispersion relations of a periodic structure \cite{Capolino2017theory_resonators}. At these points, some or all of the modes of the structure coalesce (in polarization and wavenumber) and the group velocity of light vanishes. The dispersion relations in the vicinity of these points scales as $\omega-\omega_{\mathrm {EP}}\propto(k-k_\mathrm{EP} )^M$ with $M\geq2$ \cite{Capolino2017theory_resonators}. Unlike second order EPs ($M=2$) also called regular band edge (RBE), in finite periodic structures these high-order SPs are characterized by the coalescence of both propagating and evanescent modes (total of $M$ modes) into a single real-wavenumber degenerate Bloch mode, as well as algebraic non-Bloch eigenmodes \cite{figotin2011slow,Capolino2017theory_resonators}. This coalescence leads to dramatic field enhancement, high optical density of states \cite{othman_giant_2016}, and abnormal scaling laws for transmission, reflection~\cite{anisotropic_layers_Figotin2005}, quality (Q) factors~\cite{Capolino2018anomulousQ}, absorption~\cite{SL_absorption2007}, and gain~\cite{othman_giant_2016}. Consequently, structures operating in the frozen-mode regime provide a versatile platform for optical switching, sensing, power amplifiers, and low-threshold lasers \cite{wang2010slowlight_sensing,brimont2012slowlight_modulator,Band_edge_laser_Dowling1994,veysi2018band_edge_laser,zamir2023lowthreshold, herrero2025ThresholdDDFB, guo2025semi_DBElaser_demo}.

Among the froze mode regimes the two lowest-order ones  are the third-order called stationary inflection point (SIP), and the fourth-order called degenerate band edge (DBE). Despite sharing slow group velocity characteristics, their physical properties differ fundamentally: the SIP is inherently asymmetric and lacks an adjacent bandgap (preventing standing wave formation), whereas the DBE is symmetric and bounds a photonic stopband. 

Over the past two decades, various periodic structures have been proposed for realizing such stationary points, including coupled waveguides arrays with Bragg reflectors or etched holes \cite{mealy2022distributed_feedback_gratings,sukhorukov20082D_WGs_with_holes_numerically,wood2015ridge_WG_with_holes,almhmadi2022slowLightDBE, furman2023SIPBragg}, arrays of sub-wavelength resonators \cite{kornovan2021high_Q_localized}, asymmetric serpentine waveguide \cite{herrero2022asymmetric_serpentine}, and ring resonators coupled to waveguides \cite{Capolino2017theory_resonators,Capolino2018anomulousQ, zamir2023lowthreshold}. However, SPs are EPs, hence they are very sensitive to perturbations and their practical utilization requires precise geometric tuning, simple geometries with high tolerance to fabrication errors and compatibility with standard manufacturing processes.

In this letter, we present a systematic methodology for realizing high-order SPs using single multimode silicon waveguides.
In contrast to coupled multiple waveguides, where the gap between the waveguides induces a very sensitive coupling mechanism which affects the refractive indices of the modes, in {\em multimode waveguides} the refractive index of each mode is determined by the effective waveguide width. Consequently, using multimode waveguides may improve tolerance to fabrication errors arising from waveguide spacing variations such as those in \cite{Capolino2018anomulousQ, herrero2025ThresholdDDFB, guo2025semi_DBElaser_demo,zamir2026DBE_silicon_gratings,paul2024experimentalSIP}. We demonstrate our methodology by designing three dimensional structures exhibiting a DBE and a SIP on a standard Silicon-on-Insulator (SOI) platform. Both DBE and SIP architectures are realized within a standard $h=220\mathrm{nm}$ single-etched silicon layer. Such designs eliminate complex multi-layer alignment steps and offer a straightforward, robust path toward integrated high-order SPs devices. Furthermore, we outline how this framework can be generalized to engineer even higher-order SPs in Silicon multimode waveguides. Finally, we investigate a finite-length DBE resonant cavity and show that its quality factor follows the characteristic $Q \propto N^5$ scaling law with the number of unit cells, $N$.

\begin{figure}[ht]
    \centering
        \centering
        \includegraphics[width=0.47\textwidth]{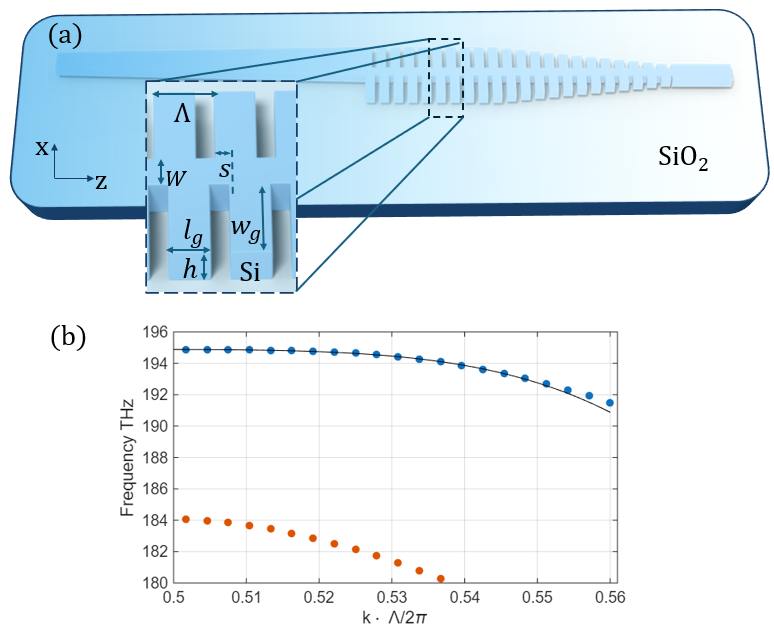}
        
         \caption{(a) Multimode periodic Si waveguide in a SiO$_2$ cladding, supporting a DBE and an RBE at lower frequency. (b) The corresponding Bloch dispersion diagram for a design with the parameters listed in Table~\ref{table:geometrical_parameters}. The blue branch shows the DBE at $k\Lambda / (2\pi)=0.5$.}
         \label{fig:DBE_s_d}
\end{figure}

\begin{figure}[h]
        \centering
        \includegraphics[width=0.47\textwidth]{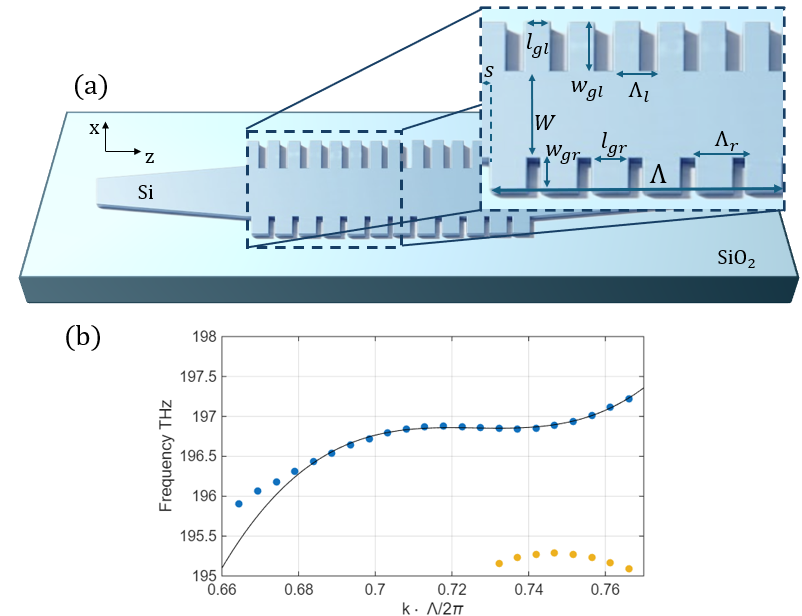}
        
         \caption{(a) Multimode periodic waveguide for realizing an SIP. (b) The corresponding Bloch dispersion diagram  for a design with the parameters listed in Table~\ref{table:geometrical_parameters}. shows an SIP at $k\Lambda/(2\pi)=0.726$}
        \label{fig:SIP_s_d}
\end{figure}

We first present the fundamental design principles for realizing a DBE and a SIP. To realize a DBE, the waveguide shall support four propagating modes (two modes in each direction). Furthermore, a coupling mechanism, such as gratings or etched holes \cite{gutman2012slowlight_gratings_analytical,mealy2022distributed_feedback_gratings, almhmadi2022slowLightDBE, herrero2025ThresholdDDFB, zamir2026DBE_silicon_gratings,burr2013Si_WG_with_holes}, is required to couple \emph{all modes}. Because mirror symmetry prohibits the existence of a DBE, such symmetry in the structure must be eliminated \cite{mealy2022Role_of_symmetries} by introducing a longitudinal shift between the coupling elements (Fig.~\ref{fig:DBE_s_d}a).   
To realize an SIP, the waveguide shall support three propagating modes in each direction. Additionally, transverse mirror symmetry (orthogonal to the propagation direction) must be broken (as for the DBE). Such asymmetry can be achieved by introducing distinct grating dimensions on opposite sides of the waveguide (see Fig.~\ref{fig:SIP_s_d}a). Specifically, assigning different periodicities to each side facilitates the necessary cross-coupling between the different modes. This configuration results in a larger supercell, where the overall structural periodicity is determined by the least common multiple of the two individual grating periods.
\begin{table*}[t]
 \centering
    \caption{Geometrical parameters for structures exhibiting DBE and SIP.}
    \begin{tabular}{ccccccccccc}
        Parameter (nm) & $\Lambda$ & $\Lambda_{l}$ & $\Lambda_{r}$ & $w_{gl}$ & $w_{gr}$& $l_{gl}$ &$l_{gr}$ & $S$ & $W$ & $h$\\
        \hline
        DBE & 320 & 320& 320 & 520 & 520 & 220 & 220 & 70 & 200 & 220\\
        SIP & 2100 & 300 & 350 & 500 & 290 & 180 & 210 & 140 & 800 & 220\\            
    \end{tabular}
    \label{table:geometrical_parameters}
\end{table*}

We begin by analyzing the periodic multimode structure shown in Fig.~\ref{fig:DBE_s_d}a, which is engineered to exhibit a DBE. It consists of a single silicon waveguide embedded in SiO$_2$. The structure utilizes identical sidewall gratings on both sides, shifted with respect to each other in the $z$ direction by $S$. The structural parameters are summarized in Table~\ref{table:geometrical_parameters}. As previously discussed, a DBE requires a multimode waveguide supporting four interacting modes capable of power exchange. Note that while the narrowest region of the waveguide's width ($W=200\mathrm{nm}$) supports only a single transverse-electric (TE) mode, the waveguide supports two TE-like modes. The effective refractive indices of the TE-like modes can be estimated using a uniform straight waveguide with effective width. This effective width (which includes the lateral grating segment as well as the narrowest segment of the unit cell) is given by $W_\mathrm{eff}=(W+2w_g) l_g/\Lambda+W (\Lambda-l_g)/\Lambda=915~\mathrm{nm}$. We model and optimize the dispersion relation using three-dimensional finite difference time domain (3D-FDTD) simulations, following the optimization framework outlined in \cite{zamir2026DBE_silicon_gratings}. First, we calculate the propagation constants of the even and odd modes for an unperturbed waveguide of width $W_\mathrm{eff}$ at $\lambda\approx1550\mathrm{nm}$. The grating period $\Lambda$ is chosen to satisfy the phase-matching condition that simultaneously enables cross-modal coupling (between even and odd modes) and contra-directional coupling (between forward- and backward-propagating modes). Finally, the grating depth and duty cycle are optimized while maintaining the target width $W_\mathrm{eff}$, in order to obtain a DBE. 

Fig.~\ref{fig:DBE_s_d}b shows the obtained modal dispersion with a clear DBE at $f\approx 195~\mathrm{THz}$ (upper branch). To quantitatively verify the fourth-order degeneracy, we fit the dispersion curve in the immediate vicinity of the band edge to a fourth-order polynomial:
\begin{equation}\label{eq:1}
    f-f_\mathrm{DBE}=b_\mathrm{DBE} (\hat{k}-0.5)^2+a_\mathrm{DBE} (\hat{k}-0.5)^4,
\end{equation}
where  $\hat{k}=k\Lambda/(2\pi)$ is the normalized Bloch wavenumber. The polynomial fit yields the coefficients  $|b_\mathrm{DBE}|=254~\mathrm{THz}$ and $|a_\mathrm{DBE}|\approx 2.4\times10^5~\mathrm{THz}$. As the quadratic coefficient dominates by approximately three orders of magnitude $(|b_\mathrm{DBE}|\ll |a_\mathrm{DBE})|$, the dispersion in the DBE vicinity is governed by $M=4$, confirming the formation of a fourth-order EP degeneracy, as shown in the Appendix of \cite{herrero2025ThresholdDDFB}.

Next, we turn to the configuration designed to exhibit an SIP, shown in Fig.~\ref{fig:SIP_s_d}a, which comprises a single {\em multimode} silicon waveguide on top of a SiO$_2$ substrate. In accordance with the established SIP design rules, the transverse ($x$-axis) structural symmetry of the proposed waveguide is broken by applying asymmetric sidewall grating dimensions. The necessary intermodal coupling among all three modes is then achieved by implementing distinct periodicities for the left (+$x$ direction) ($\Lambda_{\text{l}}$) and right (-$x$ direction) ($\Lambda_{\text{r}}$) gratings. Because an SIP involves coalescence of three co-propagating modes (requiring overall six interacting modes), the waveguide's effective mean width, $ W_\mathrm{eff}=  W_\mathrm{eff}^{l}+W_\mathrm{eff}^{r}=1.27~\mathrm{\mu m}$, with 
\begin{equation}
{
\begin{aligned} \label{eq:2}
       W_\mathrm{eff}^{l} &=
    \left(\frac{W}{2}+w_{gl}\right) \frac{l_{gl}}{\Lambda_{l}}+\frac{W}{2}\frac{(\Lambda_{l}-l_{gl})}{\Lambda_{l}}\\
    W_\mathrm{eff}^{r} &=\left(\frac{W}{2}+w_{gr}\right) \frac{l_{gr}}{\Lambda_{r}}+\frac{W}{2} \frac{(\Lambda_{r}-l_{gr})}{\Lambda_{r}},
\end{aligned}
}
\end{equation}
is chosen such that the TE-like modes are supported.

In our design, $\Lambda_{l}$  satisfies the phase-matching condition needed to connect the first and second TE modes, while $\Lambda_{r}$ facilitates the connection between the second and third TE modes of the mean multimode waveguide with width $W_\mathrm{eff}$. The longitudinal shift between the upper and lower gratings in a supercell, indicated by $S$, enables the coupling of odd and even modes. This parameter is defined as the spatial offset between the first upper and lower grating elements at the left edge of each unit supercell. The total period of the unit supercell, $\Lambda$, corresponds to the least common multiple of the two individual grating periods. In the design detailed in Table~ \ref{table:geometrical_parameters} (row 2) this period is: $\Lambda=7\Lambda_{l}=6\Lambda_{r}$.

The resulting Bloch dispersion relation exhibits a clear SIP at a frequency of $\approx 197\mathrm{THz}$, as shown in Fig.~\ref{fig:SIP_s_d}b. To quantitatively verify the third-order scaling, we fit the dispersion curve near the SIP to a third-order polynomial:
\begin{equation}\label{eq:3}
    f-f_\mathrm{SIP} =b_\mathrm{SIP}  (\hat{k}-\hat{k}_\mathrm{SIP} )+a_\mathrm{SIP}(\hat{k}-\hat{k}_\mathrm{SIP})^3
\end{equation}
The fitting yields coefficients $|b_\mathrm{SIP}| \approx0.8~\mathrm{THz}$  and $|a_\mathrm{SIP}| \approx6.28\cdot 10^3~\mathrm{THz}$. Because the cubic coefficient $a_\mathrm{SIP}$ dominates the linear term $b_\mathrm{SIP}$  by approximately four orders of magnitude ($|b_\mathrm{SIP}|\ll |a_\mathrm{SIP}|$), the dispersion is governed by $M=3$, confirming the formation of a third-order exceptional point.

The methodology that was presented here for the SIP and DBE SPs can be systematically generalized to engineer higher-order SPs, where the design rules depend on the parity of the SP. To realize an SP of an even-order $M$, the mean effective width of the multimode waveguide must be scaled to support $M/2$ modes (in our case TE-like modes). Inter-modal coupling is then achieved by introducing coupling mechanisms such as: side gratings, top gratings or etched holes. The coupling elements should have proper periodicities depending on the refractive indices of the modes intended to be coupled~\cite{gutman2012slowlight_gratings_analytical,zamir2026DBE_silicon_gratings}. For instance, generating a 6th-order SP \cite{nada20206sixth_DBE} requires three modes in each direction. This can be realized by combining sidewall gratings (as done in our proposed DBE structure) with a central row of etched holes with periodicity that enables coupling between the first and third modes~\cite{burr2015MM_holes_DBE_asymptotic_behavior,paul2021frozen_SIP_DBE_with_holes_structures,almhmadi2022slowLightDBE}. Conversely, an SP of odd-order $M$ necessitates a structure supporting $M$ co-propagating TE modes, alongside the strict requirement to break transverse mirror symmetry. This symmetry breaking is accomplished by introducing asymmetric structural dimensions, such as distinct grating lengths or hole sizes. As an example, a 5th-order SP could be engineered using asymmetric side gratings alongside two internal rows of etched holes to couple the first mode to the fifth, and the second mode to the fourth. Naturally, higher-order SPs expand the parameter space, making dimensional optimization considerably more computationally demanding.

We now examine the resonant properties of cavities made of finite-length waveguides with $N$ unit cells. For simplicity, and without loss of generality, we focus on the DBE supporting structure. Because there is a shift $S$ between the left and right gratings, its boundaries are not mirror images of each other. We introduce non-symmetric input and output ports as in Fig.~\ref{fig:DBE_s_d}a. The input port is designed as a tapered waveguide that gradually increases its width from $400~\textrm{nm}$ to the width of $w_{g}+W=720~\textrm{nm}$. On the output port instead the gratings are reduced linearly over 12 cells to approach approximately $400~\textrm{nm}$  width, as shown in Fig.~\ref{fig:DBE_s_d}a. The output of the waveguide is terminated on a single-mode $400~\textrm{nm}$ waveguide, as the one at the entrance.  
Figure~\ref{fig:DBE_s_d}a is an example for such finite structure design consisting of $N=10$ unit cells, besides the 12-cell tapering. 

\begin{figure}[h]
        \centering
      \includegraphics[width=0.3\textwidth]{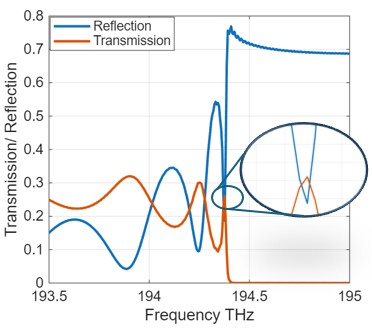}
        \caption{Transmission and reflection of a DBE cavity made of $N=50$ unit cells and tapering on each side as in Fig.~\ref{fig:DBE_s_d}a.}
        \label{fig:DBE_T_R_50UC}
\end{figure}

Figure~\ref{fig:DBE_T_R_50UC} shows the  reflection and transmission of a structure consisting of $N=50$ unit cells. Reflection and transmission are defined as $\left|\frac{E_\mathrm{out}}{E_\mathrm{inc}}\right|^2$, i.e., as the the electric field either reflected back at the input port or transmitted to the output port, normalized by the incident field. 
The figure reveals several key spectral features. Above $\approx194.4\mathrm{THz}$, the reflection stabilizes at approximately $70\%$, and the transmission goes to zero. This is consistent with the photonic bandgap that can be identified in the Bloch dispersion relation in Fig.~\ref{fig:DBE_s_d}b. Below this frequency, multiple resonance peaks emerge, becoming increasingly narrower and more densely spaced as they approach the DBE. Near the DBE frequency that was observed in the Bloch dispersion ($\approx195\,\mathrm{THz}$), the transmission exhibits a narrow peak, whereas the reflection shows a corresponding sharp notch. These properties align with the zero group velocity at the DBE, which significantly enhances the resonance $Q$-factor. Notably, the resonant peak and the notch frequencies $f_{\mathrm{r},m}$, with $m=1,2,...$ (where $m=1$ denotes the closest one), occur in the passband slightly below the DBE frequency predicted by the dispersion relation. 
 
\begin{figure}[h]
        \centering
    \includegraphics[width=0.35\textwidth]{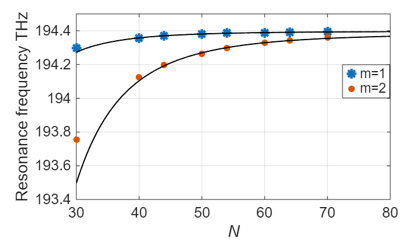}
        \caption{Asymptotic trend of the two closest resonance frequencies to the DBE, $f_{\mathrm{r},m}$, as function of the number of unit cells $N$, following \eqref{eq:res_fit}. In blue stars the closest resonance ($m=1$), in orange circles the second closest resonance ($m=2$).}
        \label{fig:resonances_vs_N}
\end{figure}

Figure~\ref{fig:resonances_vs_N} plots the frequencies of the first ($m=1$) and second ($m=2$) resonances closest to $f_\mathrm{DBE}$ as a function of the number of unit cells $N$ in the structure. Following \cite{anisotropic_layers_Figotin2005, veysi2018band_edge_laser,burr2013Si_WG_with_holes}, we fit both resonance frequencies for large $N$ with the DBE-induced asymptotic scaling
\begin{equation} \label{eq:res_fit}
    f_{\mathrm{r},m}=f_{\mathrm{D}} - a_m/N^4.
\end{equation}
As the number of unit cells increases, the resonances rapidly converge to DBE frequency $f_{\mathrm{D}}$. We use fitting between $N=40$ and $N=70$ for $m=1$, and between $N=44$ and $N=70$ for $m=2$, leading to the two $m$-dependent coefficients evaluated as  $a_1 \approx 10^{5}~\mathrm{THz}$ and $a_2 \approx 7 \times 10^{5}~\mathrm{THz}$.  Note that in principle  $f_{\mathrm{D}}$ here evaluated should be the same as $f_\mathrm{DBE}\approx195~\mathrm{THz}$ calculated from the modal dispersion. However, minor differences in numerical meshing between a large cavity structure and the small unit cell used for modal-dispersion simulations introduce a slight spectral discrepancy between the two DBE calculated frequencies. Indeed, the effect of such slight mesh difference is enhanced near the DBE because this is a fourth order EP \cite{Capolino2017theory_resonators}. Here,  we estimate the DBE frequency $f_\mathrm{D}$ as part of the asymptotic fitting  \eqref{eq:res_fit} used to approximate the two closest resonances, leading to the two very close values $f_{\mathrm{D}} \approx 194.40~$THz for $m=1$  and  $f_{\mathrm{D}} \approx 194.38~$THz for $m=2$, further verifying the asymptotic nature of the DBE resonance frequencies.
 
\begin{figure}[h]
        \centering
      \includegraphics[width=0.38\textwidth]{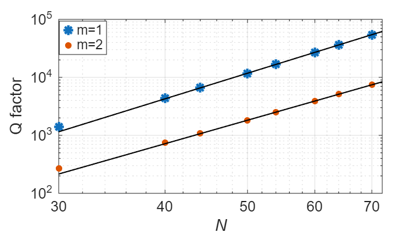}
        \caption{Quality factor at the two closest resonances to the DBE,  $f_{\mathrm{r},m}$, shown in Fig.~\ref{fig:resonances_vs_N}, as function of the number of unit cells $N$.}
        \label{fig:Q_factor}
\end{figure}

Figure~\ref{fig:Q_factor} depicts the $Q$ factor of the two closest resonances to the DBE frequency, versus the number of unit cells $N$ on a logarithmic scale. The $Q$-factor of each resonance is extracted from the exponential decay rate of the numerically obtained time-domain electro-magnetic field at the output port at the $N$-dependent cavity resonance. 
For $m=1$ and $N \geq 40$, the quality factor scales as $N^\alpha$ with $\alpha \approx 4.55$. This closely approaches the theoretical $N^5$ scaling law of the DBE~\cite{Capolino2017theory_resonators, Capolino2018anomulousQ}, demonstrating that characteristic DBE property is clearly manifested even in finite structures. For $m=2$, the quality factor exhibits a similar trend with $\alpha \approx 4.18$. Because the second resonance lies further from the DBE frequency, reaching the asymptotic theoretical scaling law would require larger $N$. 

In conclusion, we have shown that high-order stationary points can be achieved by using a  {\em multimode} silicon waveguide with later gratings that is a simpler realization than coupled single-mode waveguides proposed earlier. Specifically, we presented the realization of both an SIP and a DBE across two distinct configurations of a corrugated multimode waveguide. We showed that an SIP can be induced by combining two sub periodicities of coupling elements, such as sidewall gratings, within a multimode waveguide. Finally, through analysis of a finite structure exhibiting a DBE, we demonstrated that the resonance $Q$-factor scales approximately as $N^5$, confirming that signature DBE phenomena are preserved in finite geometries with a number of subwavelength unit cells as small as $30$.

\printbibliography

\end{document}